\documentclass[twocolumn]{aastex701}

\usepackage{graphicx}
\usepackage{multirow}
\usepackage{amsmath,amssymb,amsfonts}
\usepackage{amsthm}
\usepackage{bm}
\usepackage{mathrsfs}
\usepackage{xcolor}

\begin{document}

\title{A nearly invariant $\Lambda$CDM trajectory in the baryon acoustic oscillation phase diagram}

\author[0000-0003-2240-7031]{Weikang Lin}
\email{weikanglin@ynu.edu.cn}
\affiliation{South-Western Institute for Astronomy Research, Key Laboratory of Survey Science of Yunnan Province, Yunnan University, Kunming, Yunnan 650500, People's Republic of China}

\begin{abstract}

We show that the concordance $\Lambda$CDM cosmological model predicts a nearly invariant trajectory in the baryon acoustic oscillation (BAO) phase diagram, namely the two-dimensional phase space spanned by the transverse angular size of the drag-epoch sound horizon, $\theta_{\rm d}$, and its \emph{logarithmic} redshift span, $\Delta z/z$. This trajectory depends only on the angular size of the sound horizon at recombination together with the tight relation between the two sound horizons. Deviations from this trajectory therefore signal departures from $\Lambda$CDM, enabling a new, assumption-minimized null test of $\Lambda$CDM using BAO measurements. Using updated DESI measurements, including the latest Ly$\alpha$ full-shape result, we find a late-time slope steeper than the $\Lambda$CDM trajectory at approximately $2.4\sigma$, without the inclusion of Type Ia supernova data or the full CMB anisotropy spectra. Such behavior can arise in dynamical dark-energy models, but the observed slope is somewhat steeper than that reproduced by the commonly adopted CPL parameterization as constrained by uncalibrated standard rulers alone. This modest deviation does not constitute a detection of departures from $\Lambda$CDM, but illustrates the sensitivity of the new null test.
\end{abstract}


\section{Introduction}\label{sec:intro}

In the era of precision cosmology, ongoing and upcoming surveys are pushing observational frontiers and probing increasingly subtle signatures of new physics. Intriguingly, several recent results have revealed persistent but debated discrepancies that may hint at physics beyond the concordance $\Lambda$CDM cosmological model, such as  the Hubble tension and the 
possible detection of dynamical dark energy (DE),  
see \citep{Verde:2019ivm, CosmoVerseNetwork:2025alb,Perivolaropoulos:2021jda,Abdalla:2022yfr,Dong:2023jtk,DESI:2024hhd,DESI:2025zgx,Dong:2025ukl} for recent reviews. Among the key observational pillars of modern cosmology and probes of dark-sector physics is the baryon acoustic oscillation (BAO; \citep{1970ApJ-Peebles-Yu,1970-Sunyaev-Zeldovich,AP-test:1979Natur,1998-Eisenstein-Hu}), whose characteristic scale provides one of the most robust geometric tracers of cosmic expansion. 

Joint analyses involving multiple cosmological probes, such as combinations with Cosmic Microwave Background (CMB) anisotropies, inevitably intertwine early-universe physics with observational systematics from different datasets, which can complicate the interpretation of potential deviations from the concordance cosmological model \citep{Lin_Mack_Hou_2020,Lin:2021sfs,Moresco:2022phi,Giare:2025pzu}. In particular, there are concerns that the apparent deviation from $\Lambda$CDM reported in \citep{DESI:2024hhd,DESI:2025zgx,DESI:2025fii} may arise from discrepancies between BAO and Type~Ia supernova measurements \citep{Efstathiou:2024xcq,Giare:2025pzu,Wang:2025mqz,Ong:2026tta}, 
and/or from tension between the full scale dependence of CMB anisotropies and the purely geometrical standard rulers \citep{Wang:2025mqz}. The latter may also relate to the problem of reionization optical depth \citep{Sailer:2025lxj} or the recombination history \citep{Mirpoorian:2025rfp}. 

These issues have motivated assumption-minimized tests of late-time cosmological models based solely on geometrical information spanning recombination to the present \citep{Lin:2021sfs,Pogosian:2024ykm,Wang:2025mqz}. While the constraining power on late-time cosmology is largely retained, the apparent deviation from $\Lambda$CDM has been shown to be reduced.

Another challenge is the wide range of nonstandard cosmological models proposed in the literature \citep{Joyce:2014kja,Ishak:2018his,Frusciante:2019xia,Yang:2024kdo}. Commonly adopted parameterizations of DE, such as the CPL model \citep{Chevallier:2000qy,Linder:2002et}, do not necessarily provide accurate descriptions of physically motivated DE models or capture their characteristic departures from $\Lambda$CDM. In this context, model-independent null tests of the standard $\Lambda$CDM model, such as the $O_{\rm m}(z)$ diagnostic \citep{Sahni:2008xx,Zunckel:2008ti} and the extended Clarkson–Bassett–Lu test \citep{Heinesen:2026wwy} that originally was proposed to test FRWL universe not specifically $\Lambda$CDM \citep{Clarkson:2007pz}, have provided important complements to model-based cosmological analyses. Such tests typically seek quantities that remain invariant with redshift and can be constructed directly from BAO measurements.

We investigate the relation between two BAO measurements, the transverse angular size of the sound horizon, $\theta_{\rm d}$, and its logarithmic redshift span, $\Delta z/z$, inspired by the ability of phase-space representations to reveal hidden structures and correlations. We refer to the BAO phase diagram as this two-dimensional representation of BAO measurements. We find that, once the CMB constraint on the angular size of the sound horizon at recombination $\theta_*$ is incorporated with the sound horizon uncalibrated, $\Lambda$CDM predicts a nearly invariant phase-space trajectory. Nonstandard cosmological models exhibit distinct signatures in this space, allowing different classes of departures from $\Lambda$CDM to be distinguished through their characteristic trajectories. 

In this work, we investigate the origin of this invariance, explore its utility as an assumption-minimized null test and its advantages over conventional model-based analyses, and apply it to recent DESI BAO measurements.

\section{The BAO Phase Diagram}
Throughout this work, we use the DESI BAO measurements of \citet{DESI:2025zgx}, replacing their Ly$\alpha$ measurement at $z_{\rm eff}=2.33$ with the updated joint BAO and Alcock--Paczynski constraint of \citet{DESI:2026lnd}. We call this combination the updated DESI BAO set.

\begin{figure}
    \centering
    \includegraphics[width=0.99\linewidth]{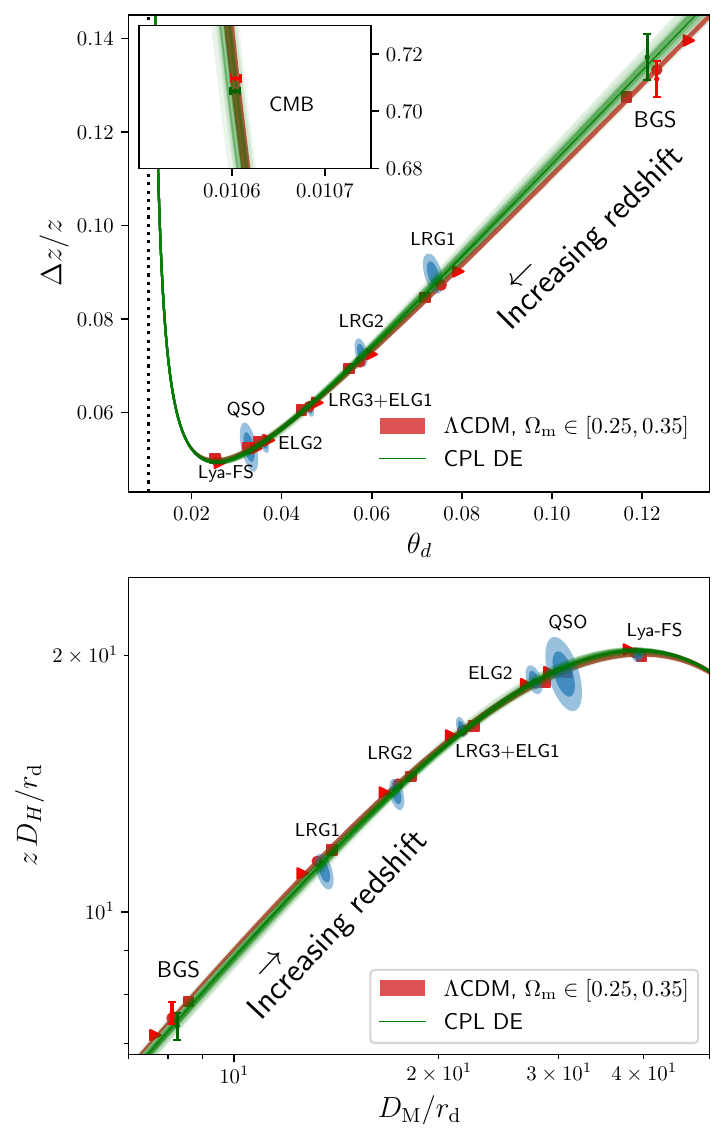}
    \caption{Top panel: The BAO phase diagram in the $\theta_{\rm d}$–$\Delta z/z$ plane. Contours show the updated DESI BAO set. The red band represents the $\Lambda$CDM trajectories for $\Omega_{\rm m}\in[0.25,\,0.35]$ incorporated with uncalibrated $\theta_*$. Square, circle, and triangle symbols denote the $\Lambda$CDM predictions for $\Omega_{\rm m}=0.35$, $0.30$, and $0.25$, respectively, evaluated at the redshifts of the BAO measurements. Varying $\Omega_{\rm m}$ primarily shifts these points along the nearly invariant $\Lambda$CDM trajectory, particularly at low redshift. The green curves show the CPL DE model constrained by the uncalibrated standard-ruler analysis of \citep{Wang:2025mqz} with the updated DESI BAO set. Bottom panel: The same BAO phase diagram expressed in the $D_{\rm M}/r_{\rm d}$–$zD_H/r_{\rm d}$ plane.}

    \label{fig:mcmc}
\end{figure}

The BAO phase diagram provides a unified representation of standard rulers, including late-time BAO measurements and the CMB measurement of $\theta_*$. The CMB measurement of $\theta_*$ is incorporated into the BAO phase diagram through the uncalibrated sound-horizon approach \citep{Lin:2021sfs,Wang:2025mqz} (hereafter ``incorporated with uncalibrated $\theta_*$'', although it is the sound horizon uncalibrated). See Appendix~\ref{sec:unified-description-rulers} for further details, including the placement of the point labeled ``BGS’’ in the diagram. In the top panel of Figure~\ref{fig:mcmc}, we present the updated DESI BAO set with their $1\sigma$ and $2\sigma$ contours in the phase diagram. Also overplotted are the $\Lambda$CDM region (red), corresponding to $\Omega_{\rm m}\in[0.25,\,0.35]$ and incorporated with uncalibrated $\theta_*$, and the curves (green) of a representative subset of Markov Chain Monte Carlo (MCMC) samples of the CPL DE parameterization, taken from the uncalibrated standard-ruler analysis of \citep{Wang:2025mqz}. Modern cosmological observations typically constrain $\Omega_{\rm m}$ to within a few percent under the $\Lambda$CDM assumption. The displayed $\Lambda$CDM range therefore encompasses essentially all the values of $\Omega_{\rm m}$ of practical interest.

From low to high redshift, the BAO measurements trace an evolutionary track in the phase diagram, moving from the upper-right toward the lower-left region and then rising rapidly beyond $z \sim 3$. The vertical dotted line denotes the asymptotic limit of $\theta_{\rm d}$ corresponding to placing the drag-epoch sound horizon at the particle horizon, that is, at the comoving distance in the limit of infinite redshift.

The standard presentation of BAO measurements typically displays each BAO measurement separately as a function of redshift. Such a presentation does not readily reveal the correlation between the two BAO measurements. The BAO phase diagram complements this conventional presentation by displaying the two measurements jointly, thereby making their correlation immediately apparent. 

The quantities $\theta_{\rm d}$ and $\Delta z/z$ are the inverses of the commonly reported $D_{\rm M}/r_{\rm d}$ and $zD_H/r_{\rm d}$ \citep{DESI:2024uvr}, respectively:
\begin{align}
    \theta_{\rm d} &= \frac{r_{\rm d}}{D_{\rm M}(z)},\\
    \frac{\Delta z}{z} &= \frac{r_{\rm d}}{zD_H(z)}
    =\frac{r_{\rm d}H(z)}{z},
\end{align}
where $D_{\rm M}$ is the transverse comoving distance and $D_H=1/H$ in units with $c=1$. The quantities $\theta_{\rm d}$ and $\Delta z/z$ therefore contain no additional information beyond that encoded in the conventional BAO distance ratios. Thus, the novelty of the BAO phase diagram does not lie in the choice of variables themselves, but in the identification of a previously unnoticed near-invariant $\Lambda$CDM trajectory in phase space that forms the basis of a new null test of $\Lambda$CDM. The BAO phase diagram constructed in the $D_{\rm M}/r_{\rm d}$–$zD_H/r_{\rm d}$ plane is shown in the bottom panel of Figure~\ref{fig:mcmc}. Throughout this paper, we primarily refer to the top panel, as it provides a more natural connection to the CMB angular scale $\theta_*$ and makes the late-time signatures of non-standard cosmological models more apparent. 


\section{A Near-Invariant $\Lambda$CDM Trajectory}
Remarkably, once incorporated with uncalibrated $\theta_*$, the $\Lambda$CDM model predicts that the two BAO measurements, $\theta_{\rm d}$ and $\Delta z / z$, follow nearly a unique curve with only a small intrinsic variance in the BAO phase diagram. As seen from the top panel of Figure~\ref{fig:mcmc}, the $\Lambda$CDM curves with $\Omega_{\rm m}\in[0.25,\,0.35]$ follow nearly the same trajectory ($\Lambda$CDM trajectory). The nearly invariant phase-space trajectory can equivalently be expressed in terms of $D_{\rm M}/r_{\rm d}$ and $zD_H/r_{\rm d}$ (note the product with $z$) as shown in the bottom panel of Figure~\ref{fig:mcmc}. However, such a nearly invariant $\Lambda$CDM trajectory is not readily apparent in the conventional redshift-based presentation of BAO measurements. This near invariance arises from two effects.

First, the constraint on the angular size of the sound horizon at recombination provides a strong early-Universe anchor in the BAO phase diagram, as illustrated in the inset in the top panel of Figure~\ref{fig:mcmc}. Because the two sound-horizon scales are tightly correlated and differ only slightly, the precise CMB measurement of $\theta_*$ tightly couples $\Omega_{\rm m}$ and $H_0r_{\rm d}$ within $\Lambda$CDM, effectively reducing the number of degrees of freedom of the BAO phase curves. The small difference between the two scales is accounted for following the prescription described in Appendix~\ref{sec:unified-description-rulers}.

Second, although varying $\Omega_{\rm m}$ modifies the redshift dependence of the individual measurements $\theta_{\rm d}$ and $\Delta z / z$, these dependencies largely cancel in the BAO phase diagram. As a result, varying $\Omega_{\rm m}$ within the interval $[0.25,\,0.35]$ primarily shifts the location of a BAO phase point along nearly the same trajectory, in particular at low redshifts. This is shown in Figure~\ref{fig:mcmc} by the symbol points, each marking the effective redshift of a BAO measurement. It is precisely this “sliding” effect along the $\Lambda$CDM trajectory that enables $\Omega_{\rm m}$ to be constrained by the observations.

By isolating the variation intrinsic to the $\Lambda$CDM model, the BAO phase diagram probes deviations induced by new physics directly in the two–dimensional measurement space, thereby rendering the method inherently model independent. 
To put the test with BAO phase diagram in a quantitative way, we first note that the late-time $\Lambda$CDM trajectory in the range $0.025 \leq \theta_{\rm d} \leq 0.1$ can be approximated by
\begin{equation}\label{eq:LCDM-curve-approximation}
\Delta z/z\simeq c_1 \theta_{\rm d} + c_2 + c_3/\theta_{\rm d} + c_4/\theta_{\rm d}^2\,,
\end{equation}
with $c_1 = 0.9940$, $c_2 \simeq 8.84 \times 10^{-3}$, $c_3 \simeq 1.91 \times 10^{-4}$, and $c_4 \simeq 5.14 \times 10^{-6}$; see the complete fitting results in Appendix \ref{sec:adopted-parameters}. Varying $\Omega_{\rm m}$ from $0.25$ to $0.35$ alters these coefficients only mildly; in particular, the late-time slope $c_1$ changes only from $0.9944$ to $0.9937$, demonstrating the stability of the $\Lambda$CDM trajectory. 

It is worth noting that, in the $z \rightarrow 0$ limit, the BAO phase curves for all cosmological models satisfy $\Delta z / z = \theta_{\rm d}$, as implied by the Hubble–Lemaître law; also see the $z\rightarrow0$ limit of the Alcock--Paczynski test \citep{AP-test:1979Natur}. Consequently, any non-trivial signature of a cosmological model in the BAO phase diagram arises from departures from $\Delta z / z = \theta_{\rm d}$ at finite redshifts. In particular, for $\Lambda$CDM the late-time behavior of this departure is well described by Eq.~\eqref{eq:LCDM-curve-approximation}, whereas nonstandard cosmological models can exhibit subtle but characteristic deviations from this relation, as will be discussed in Sec. \ref{sec:nonstandard-models}. With the advances of ongoing and upcoming galaxy surveys, these subtle effects are already beginning to be captured in current BAO measurements.

\section{Application to DESI BAO Measurements}

Comparing the data with the $\Lambda$CDM trajectory in Figure~\ref{fig:mcmc}, it becomes apparent that the departure from $\Lambda$CDM in the current DESI BAO measurements is driven primarily by a systematically steeper late-time slope exhibited by the low-redshift BAO data. We stress that this deviation is only partially captured by the CPL DE model: although its predictions trend toward the observed shift, the measurements collectively exhibit a somewhat steeper late-time slope than the CPL trajectories. Thus, the BAO phase diagram is more than a simple reformulation that incorporates the CMB measurement of $\theta_*$ on the theory side; rather, by isolating the intrinsic $\Lambda$CDM variation in the phase space, it enhances the sensitivity to possible departures from the standard cosmological model.

To quantify the deviation from the $\Lambda$CDM trajectory in the BAO phase diagram, we fit the trajectory parameterization in Eq.~\eqref{eq:LCDM-curve-approximation} to the updated DESI BAO set. We then compare the marginalized constraint on $c_1$ with the $\Lambda$CDM prediction, since $c_1$ is the most stable coefficient of the $\Lambda$CDM curve. We use only measurements that provide both $\theta_{\rm d}$ and $\Delta z/z$. Because the BAO measurement at $z_{\rm eff}=0.295$ contains only one quantity, its location in the BAO phase diagram is model dependent; we therefore exclude this point from the analysis. For the remaining six BAO measurements, the likelihood function used in the fitting is
\begin{equation}\label{eq:chi2-poly-fit}
\ln \mathcal{L}
= \sum_{i}
-\frac{1}{2}
(\bm{Q}_i - \bm{M}_i)^{T}
\bm{C}_i^{-1}
(\bm{Q}_i - \bm{M}_i)\,,
\end{equation}
where $\bm{M_i}$ is the measurement vector of $(\theta_{\rm d}, \Delta z / z )^T$ at the $i$th effective redshift and $\bm{C_i}$ is the corresponding covariance matrix. We treat each $\theta_{\rm d}$ at given effective redshift of the measurement as a nuisance parameter. Then, $\bm{Q_i}$ is composed of the sampled value of $\theta_{\rm d}$ and the corresponding $\Delta z/z$ computed from Eq.~\eqref{eq:LCDM-curve-approximation}. In an MCMC analysis, all four coefficients are sampled jointly. Then, $c_2$, $c_3$, and $c_4$, together with the nuisance $\theta_{\rm d}$ coordinate of each measurement, are left free and marginalized over.

\begin{figure}
    \centering
    \includegraphics[width=0.99\linewidth]{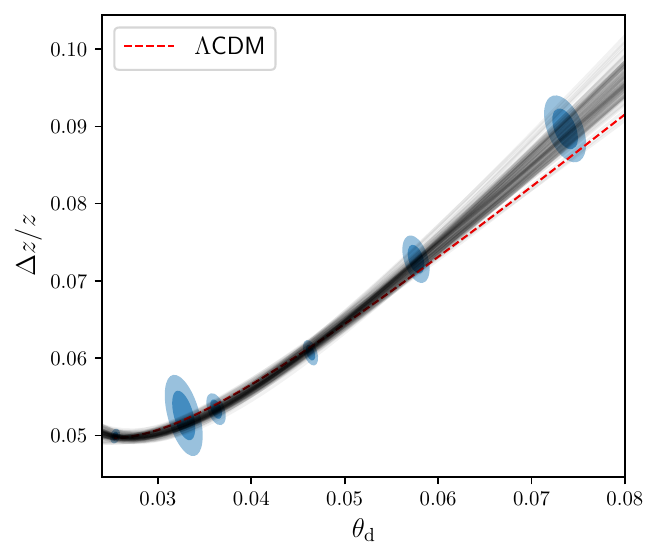}
    \caption{Fits to the BAO measurements using Eq.~\eqref{eq:LCDM-curve-approximation} to extract the late-time slope parameter. The fit uses the updated DESI BAO set.}
    \label{fig:BAO-slope}
\end{figure}

We adopt the DESI BAO measurements of \citet{DESI:2025zgx}, replacing the Ly$\alpha$ measurement at $z_{\rm eff}=2.33$ with the updated joint BAO and Alcock--Paczynski constraint from \citet{DESI:2026lnd}. The resulting marginalized constraint on $c_1$ is
\begin{equation}\label{eq:c1-DESI2025}
c_1^{\textsc{desi}} = 1.173^{+0.079}_{-0.077}\,,
\end{equation}
with the corresponding sampled fitting curves shown in Figure~\ref{fig:BAO-slope}. Neglecting the small variation in the predicted $c_1$ in the $\Lambda$CDM framework across the reasonable range of $\Omega_{\rm m}$, this corresponds to an observed slope steeper than the $\Lambda$CDM prediction at the level of $\sim 2.4\sigma$. We stress that the current results do not constitute a detection of departures from $\Lambda$CDM, but rather demonstrate the potential of the BAO phase diagram as a new null test.  Nevertheless, the observed late-time tilt motivates further investigation with future surveys.

Importantly, even after removing one BAO measurement, the (modest) significance of the departure from $\Lambda$CDM remains greater than that obtained from the CPL analysis based on uncalibrated standard rulers, which is consistent with $\Lambda$CDM at the $<2\sigma$ level \citep{Wang:2025mqz}, with the deviation further reduced when using the updated DESI BAO dataset. This difference is consistent with the collective tendency of the current DESI BAO measurements to exhibit a somewhat steeper late-time slope than the CPL trajectories. This example quantitatively illustrates that BAO phase diagram can provide greater sensitivity to departures from $\Lambda$CDM than analyses based on commonly adopted DE parameterizations, serving as a complementary and assumption-minimized diagnostic.

\section{BAO phase curves for selected nonstandard models}\label{sec:nonstandard-models}

\begin{figure}
    \centering
    \includegraphics[width=0.99\linewidth]{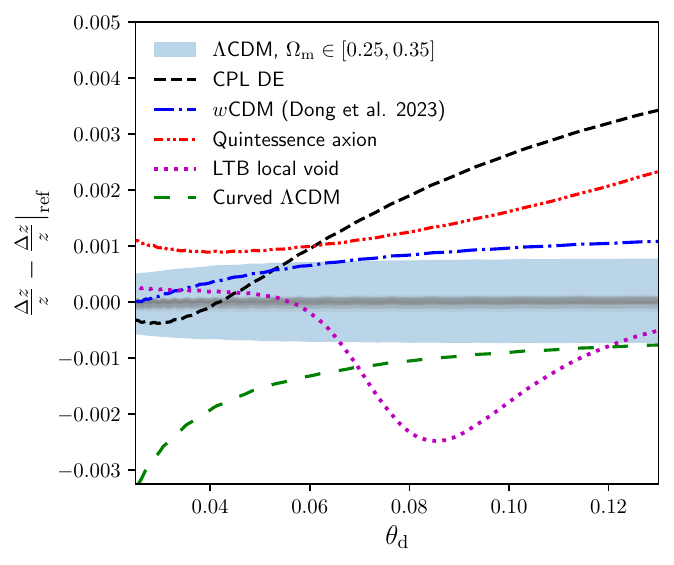}
    \caption{
    Illustrative examples of nonstandard cosmological models exhibiting characteristic deviations from $\Lambda$CDM in the BAO phase diagram. All models are incorporated with uncalibrated $\theta_*$, with parameters chosen according to motivations described in Appendix \ref{sec:adopted-parameters}. Model predictions are shown as residuals relative to the best-fit $\Lambda$CDM trajectory constrained by uncalibrated standard rulers obtained in \citep{Wang:2025mqz}. The narrow and wide shaded horizontal bands indicate the variation of the $\Lambda$CDM trajectory corresponding to the constraint from uncalibrated standard rulers and to a much extended range of $\Omega_{\rm m} \in [0.25,\,0.35]$, respectively.}
    \label{fig:nonstandards}
\end{figure}

In Figure~\ref{fig:nonstandards}, we illustrate several nonstandard models by plotting the residual difference, as a function of $\theta_{\rm d}$, between each model’s prediction for $\Delta z/z$ and the best-fit $\Lambda$CDM trajectory constrained by uncalibrated standard rulers. All models are incorporated with uncalibrated $\theta_*$. This survey is not intended to be exhaustive, but rather to illustrate the distinct qualitative signatures that different classes of non-standard cosmological models imprint in the residual BAO phase diagram. The resulting patterns suggest that the BAO phase diagram may help distinguish between different classes of departures (not just specific nonstandard model) from $\Lambda$CDM directly from BAO observations. Details of the construction of the BAO phase curves and the adopted model parameters are provided in Appendix \ref{sec:BAO-phase-curves}.

The light-blue horizontal band corresponds to $\Omega_{\rm m}\in[0.25,\,0.35]$. For comparison with current cosmological constraints, the narrow gray horizontal band shows the corresponding $\Lambda$CDM prediction derived from the MCMC samples of \citep{Wang:2025mqz}. By contrast, beyond-the-standard cosmological models readily produce deviations that fall outside the light-blue $\Lambda$CDM region.

With vanishing spatial curvature, models such as the CPL parameterized DE \citep{Chevallier:2000qy,Linder:2002et}, quintessence axion \citep{Fukugita:1994xn,Frieman:1995pm,Choi:2021aze,Lin:2025gne}, and Gpc-scale local void scenarios \citep{Ding:2019mmw}, share the property that their normalized Hubble rate asymptotically reduces to the standard $\Lambda$CDM form at high redshift,
\begin{equation}\label{eq:classI-comving}
E(z)\equiv\frac{H(z)}{H_0}\rightarrow \sqrt{\Omega_{\rm m}(1+z)^3}\,.
\end{equation}
As a result, these models follow approximately the same high-redshift $\theta_{\rm d}$–$\Delta z / z$ relation in the BAO phase diagram and primarily modify the late-time behavior of the BAO phase curve relative to $\Lambda$CDM. In particular, the BAO phase diagram reveals that dynamical DE models, such as the CPL parameterization and axion-like quintessence, can produce a systematically larger late-time slope, although the predicted slopes remain somewhat smaller than that observed. In contrast, a Gpc-scale local void effectively patches a local $\Lambda$CDM region onto a global $\Lambda$CDM background. As a result, its BAO phase curve approaches the asymptotic $\Lambda$CDM behavior at both low and high redshifts (with an effectively smaller $\Omega_{\rm m}$ locally), while producing a characteristic ``dip’’ at intermediate redshifts in the phase diagram. Such a feature is not supported by the current BAO data and is therefore disfavored; also see \citep{Marra:2010pg,Moss-etal2011-void} for the discussion of apparent cosmic acceleration. For non-vanishing spatial curvature, the main effect is to modify the geometrical relation between the radial and transverse comoving distances that becomes important at high redshifts. As a result, departure from the $\Lambda$CDM trajectory first shows in high-redshift region as the curvature parameter $\Omega_{\rm k}$ increases.

At present, there remains an observational gap between recombination and intermediate redshifts. For $15 \lesssim z \lesssim 30$, the $\Lambda$CDM trajectory can be shown to approach the approximate form (see Appendix~\ref{sec:asymptotic-behaviors})
\begin{equation}\label{eq:LCDM-curve-EOR}
\frac{\Delta z}{z}\simeq\frac{2\theta_{\rm d}^{\rm rec}}{1-\theta_{\rm d}^{\rm rec}/\theta_{\rm d}}\,.
\end{equation}
where $\theta_{\rm d}^{\rm rec}$ denotes the angular size of the drag-epoch sound horizon placed at the redshift of recombination and $\theta_{\rm d}^{\rm rec}\simeq \theta_*$. Future BAO measurements during the cosmic-dawn era \citep{Munoz:2019fkt,Munoz:2019rhi} could bridge this high-redshift gap in the BAO phase diagram and provide a stringent null test of the  $\Lambda$CDM model.

\section{Conclusion}
In this work, we introduce the BAO phase diagram. It complements the conventional presentation of BAO measurements, together providing a more comprehensive view. 
More importantly, we identify a nearly invariant $\Lambda$CDM trajectory in this phase space once the CMB constraint on $\theta_*$ is incorporated while assuming only the tight correlation between the two sound horizons.

This nearly invariant trajectory forms the basis of a new null test of the $\Lambda$CDM model. The test is assumption minimized: it is purely geometrical and relies only on BAO measurements and the tight correlation between the sound horizons at recombination and the drag epoch, without requiring a specific model of pre-recombination physics. Moreover, by largely eliminating the variations intrinsic to $\Lambda$CDM, we have demonstrated that the nearly invariant trajectory enhances sensitivity to departures from the model compared with conventional model-based analyses using the same geometrical information. 

Different classes of nonstandard cosmological models exhibit distinct signatures in the BAO phase diagram, allowing their characteristic departures from $\Lambda$CDM to be identified directly in this phase space. Current DESI BAO measurements exhibit a modestly steeper late-time slope than the $\Lambda$CDM trajectory. Although such behavior can arise from dynamical DE, the observed slope is larger than that predicted by the CPL parameterization constrained by uncalibrated standard rulers. This example illustrates that the BAO phase diagram provides an effective complementary probe of nonstandard physics and, in this case, is more sensitive to the observed departure than analyses based on the commonly adopted CPL parameterization. Upcoming galaxy surveys \citep{Euclid:2024yrr,Gong:2019yxt} are expected to deliver significantly more precise BAO measurements, enabling a more stringent assessment of the currently observed departure from the $\Lambda$CDM trajectory in the BAO phase diagram.

\begin{acknowledgements}
    This work is supported by the National Key R\&D Program of China (2024YFA1611600). It is also supported by the ``Science \& Technology Champion Project" (202005AB160002), the ``Top Team Project" (202305AT350002) and the ``Innovation Team Project'' (202105AE160021), all funded by the ``Yunnan Revitalization Talent Support Program." In addition, it is supported by the ``Yunnan Key Laboratory of Survey Science" (202449CE340002), the ``Yunnan General Grant'' (202401AT070489). ChatGPT was used to assist with minor language editing. All scientific content, analyses, interpretations, and conclusions were developed by the author.
\end{acknowledgements}

\appendix
\section{Unified description of standard rulers in the BAO phase diagram}\label{sec:unified-description-rulers}
Analyses of BAO measurements have been steadily evolving, seeking an optimal balance between constraining power and the reduction of assumptions. The widely used approach that provides the strongest constraints is the joint analysis of BAO measurements and the full CMB anisotropies, in which BAOs probe late-time cosmology while the CMB constrains early-universe physics and calibrates the sound horizon \citep{DESI:2025zgx,Planck:2018vyg}. Closely related analyses achieve comparable constraining power by combining BAO with compressed CMB constraints, which likewise rely on an assumed early-universe model and provide a calibration of the sound horizon \citep{Bond:1997wr,Efstathiou:1998xx}. 
The limitation of such joint analyses is their reliance on multiple assumptions, which may introduce systematic or model biases. A conservative approach treats the sound-horizon scale as an unknown quantity combined with the Hubble constant into a single parameter \citep{LHuillier:2016mtc,Pogosian-Jedamzik2020}. This has become another popular method of analysis adopted in recent works e.g., \citep{DESI:2024mwx,DESI:2025zgx,Guo:2024pkx,Pedrotti:2024kpn,Sharma:2025iux,Mehrotra:2025hnw,Ming:2025mrs} and relies only on the constancy of the comoving sound horizon at the drag epoch but at the cost of much reduced constraining power. 

A balanced approach, proposed by \citet{Lin:2021sfs} and further developed by \citet{Wang:2025mqz} (also see \citet{Pogosian:2024ykm}), exploits the tight correlation between the sound horizons at the drag epoch and at recombination and provides a robust framework: it retains most of the constraining power of the full analysis for late-time cosmological models, except for $H_0$, while relaxing assumptions about pre-recombination physics and those associated with the scale dependence of CMB anisotropies. The idea of exploiting such a tight correlation in the joint analysis of BAO and $\theta_*$ has received increasing attention in recent discussions of early-universe-insensitive cosmological constraints \citep{Vagnozzi:2023nrq,Pogosian:2024ykm,GarciaEscudero:2025lef,Pedrotti:2025ccw,Banik:2026imu}. In this work, the model curves in the BAO phase diagram are based on this balanced analysis.

We adopt $G=c=1$ throughout this work. For an FLRW universe,
\begin{equation}\label{eq:FRW-metric}
    ds^2 = -dt^2
+ a^2(t) \left[
\frac{dr^2}{1 - K r^2}
+ r^2 (d\theta^2+\sin^2\theta d\phi^2)
\right]\,,
\end{equation}
the two BAO measurements can be written as
\begin{align}
\theta_{\rm d} &= \frac{r_{\rm d} H_0}{f_{\rm M}(z)}\,,\label{eq:BAO-theta}\\
\frac{\Delta z}{z} &= \frac{r_{\rm d} H_0\, E(z)}{z}\,,\label{eq:BAO-Deltazoz}
\end{align}
where $f_{\rm M}(z)$ denotes the transverse comoving distance normalized by the Hubble distance, and $E(z)\equiv H(z)/H_0$ is the dimensionless Hubble expansion rate. We use $r_{\rm d}$ and $r_*$ to denote the comoving sound horizon scales at the drag epoch and at recombination, respectively. This formulation explicitly separates the dependence on the Hubble constant from that of the cosmological distance–redshift relation on other parameters, allowing the combination $r_{\rm d} H_0$ to be treated as a single effective parameter. A wide class of cosmological models modifies only the functional form of $f_{\rm M}(z)$. For a given model, evaluating both $\theta_{\rm d}$ and $\Delta z / z$ as functions of $z$ then generates the corresponding BAO phase curve.

While the absolute sizes of the sound horizons at recombination and at the drag epoch depend on pre-recombination physics \citep{Poulin:2018cxd,Hill:2020osr}, their tight correlation, characterized by their small difference and the scaled difference, is largely insensitive to such physics and breaks down only under extreme conditions \citep{Lin:2021sfs}. This tight correlation allows the CMB measurement of $\theta_*$ to be incorporated into analyses based on uncalibrated standard rulers, where $r_{\rm d}H_0$ is treated as a free parameter for both late-time BAO and $\theta_*$.
Later, \citet{Wang:2025mqz} pointed out that, for a wide range of cosmological models, this tight correlation can be approximated as
\begin{equation}\label{eq:UCS-simplified-prior}
\sqrt{\Omega_{\rm m}}\Delta rH_0 = (3.36 \pm 0.07) \times 10^{-4}\,,
\end{equation}
where $\Delta r=r_{\rm d}-r_*$. {\textit{Note that as long as $\Delta r$ remains small compared with $r_{\rm d}$, incorporating $\theta_*$ into the BAO analysis is insensitive to the precise value of $\Delta r$, making the method largely independent of the choice of prior in Eq.~\eqref{eq:UCS-simplified-prior}.}} Indeed, \citet{Pogosian:2024ykm} adopted a model-insensitive prior on $r_{\rm d}/r_*$, illustrating the robustness of this approach to the prior choice. A cosmological model constrained by the CMB measurement of $\theta_*$ in this manner is said to be incorporated with uncalibrated $\theta_*$. The redshift at recombination, $z_*$, is another parameter insensitive to nonstandard models, and a significant variation of $z_*$ is required to produce a noticeable change in $f_{\rm M}(z_*)$, given the large value of $z_*$. We adopt $z_* \in [1070,1120]$, which comfortably encompasses the range expected from the nonstandard models considered in this work.

The angular size of the sound horizon at recombination measured from CMB can be incorporated into the BAO phase diagram as follows. The angular size of the drag-epoch sound horizon if it were placed at the redshift of recombination can then be inferred as
\begin{equation}\label{eq:drag-sound-at-recombination}
\theta_{\rm d}^{\rm rec}=\theta_*+\frac{\Delta rH_0}{f_{\rm M}(z_*)}\,.
\end{equation}
The second term above is model dependent, but it is numerically very small. As a result, $\theta_{\rm d}^{\rm rec}$ is nearly equal to, but slightly larger than, $\theta_*$. With Eq.~\eqref{eq:UCS-simplified-prior}, such a small difference is also quite similar for different cosmological models.

The vertical position of the CMB point in the BAO phase diagram also depends on the cosmological model used to infer the corresponding $\Delta z / z$. The mean value and $1\sigma$ uncertainty of $\theta_{\rm d}$ shown in the diagram incorporate this small model-dependent offset and its additional propagated error. Similarly, the BAO measurement at $z_{\rm eff}=0.295$ from the bright galaxy sample (BGS) constrains only the combination $(\theta_{\rm d}^2\Delta z / z)^{1/3}$, its position in the phase diagram is therefore also model dependent: $\theta_{\rm d}$ is inferred from the model best fit, while the mean and uncertainty of $\Delta z / z$ account for this dependence. We note that these model-dependent points in the BAO phase diagram are not used in the quantitative analysis.

\section{Derivation of BAO Phase Curves in Cosmological Models}\label{sec:BAO-phase-curves}
\subsection{FLRW models}\label{sec:FRWuniverse}
The functions $f_{\rm M}(z)$ and $E(z)$ in a spatially curved FLRW universe with a dynamical DE read
\begin{equation}\label{eq:fM-z}
f_{\rm M}(z)=\frac{1}{\Omega_{\textsc{k}}^{1/2}}\sinh\Big[\Omega_{\textsc{k}}^{1/2}\int_0^z\frac{dz'}{E(z')}\Big]\,,
\end{equation}
where
\begin{equation}\label{eq:Ez}
E(z)=\sqrt{\Omega_{\textsc{de}}\,e_{\textsc{de}}(z)+\frac{\Omega_{\textsc{k}}}{a^2}+\frac{\Omega_{\rm m}}{a^3}+\frac{\Omega_{\rm r}}{a^4}+\sum_i\Omega_{\nu_i}e_i(z)}\,.
\end{equation}
Here the $\Omega$’s denote the present-day energy fractions of DE, spatial curvature, matter, radiation, and massive neutrinos, respectively, and they sum to unity for a closed energy budget of the Universe. We take $(-1)^{1/2}=i$ and note that $i\sinh(ix)=\sin(x)$.

Although playing only a minor role in our analyses, the radiation and neutrino terms include photons and three neutrino species—one massless and two massive with a normal mass hierarchy—such that
\begin{align}
\Omega_{\rm{r}}&=3.0337\,h^{-2}\times10^{-5}\,,\\
    \Omega_{\nu_i}&=\frac{ m_{\nu_i}}{93.14\,h^2\, {\rm eV}}\,,
\end{align}
with neutrino masses $m_{\nu_2}=0.0087\,{\rm eV}$ and $m_{\nu_3}=0.0501\,{\rm eV}$ taking the mean of the squared mass differences \citep{Esteban:2024eli,JUNO2026-Nature}. The evolution function $e_i(z)$ for each massive neutrino species can be approximated following \citet{Lin:2023fao}:
\begin{equation}\label{eq:evolution-nu}
e_i(z)=\frac{1}{a^4}\left(\frac{a^n+a_{{\rm T},i}^n}{1+a_{{\rm T},i}^n}\right)^{\frac{1}{n}}\,,
\end{equation}
with $n=1.8367$ and $a_{{\rm{T}},i}=\frac{5.28\times10^{-4}\,\rm{eV}}{m_{\nu_i}}$. The spatial curvature term is defined as usual
\begin{equation}\label{eq:Omega-K}
    \Omega_{\rm K}= -\frac{K}{H_0^2}
\end{equation}
For the CPL-parameterized DE model, we adopt
\begin{equation}\label{eq:DE-energy-fraction-wwa}
e_{\textsc{cpl}}(z)=(1+z)^{3(1+w_0+w_a)}\exp\big(-\frac{3w_az}{1+z}\big)\,.
\end{equation}

Other dynamical DE models can be incorporated in the above framework. For instance, quintessence axion $A$ is described by the effective potential
\begin{equation}
\label{eq:selfpotential}
V=\frac{V_0}{2}\left[1-\cos\left(\frac{A}{F_A}\right)\right]\,,
\end{equation}
where $F_A$ denotes the axion decay constant. The background evolution, including the computation of $f_{\rm M}(z)$ and $E(z)$ in the quintessence axion model, follows the formalism presented in Appendix B of \citet{Lin:2025gne}.

\subsection{Local Voids}\label{sec:local-voids}
Non-FLRW cosmological models can also be implemented within the above framework with some proper reformulation. As an illustrative example, we consider a local void model described by the Lemaître–Tolman–Bondi (LTB) metric \citep{Lematre-book,Tolman:1934wn,Bondi:1947}. We focus on a Gpc-scale local void, which was originally proposed as an explanation for the apparent cosmic acceleration \citep{Celerier:1999hp,Tomita:2000jj}, and has more recently been revisited in the context of the Hubble tension \citep{Ding:2019mmw,Jia:2025prq}. Our implementation of the LTB metric largely follows the formalism of \citet{Enqvist:2007vb}, which we cast into a framework where all quantities are normalized by the (global) Hubble constant.

The LTB metric can be written as follows \citep{Lematre-book,Tolman:1934wn,Bondi:1947}:
\begin{equation}\label{eq:LTBmetric}
    ds^2=-dt^2+\frac{\big[\partial_rA(r,t)\big]^2}{1-k(r)}dr^2+A^2(r,t)(d\theta^2+\sin^2\theta d\phi^2)\,,
\end{equation}
where $r$ is a comoving radial coordinate. The functional forms of $A(r,t)$ and $k(r)$ are determined after we solve for the LTB metric. We adopt the gauge $A(r,t_0)=r$ and define 
\begin{equation}\label{eq:LTB-gauge}
    b(r,t)\equiv A(r,t)/r\,,
\end{equation}
which plays a similar role as the scale factor $a$ in the FLRW universe but is now $r$ dependent. 

We assume the Universe approach an FLRW on at sufficiently large $r$ and, for some characteristic void radius $r_{\rm v}$, we define
\begin{equation}\label{eq:Hubble-infinity}
    H_0^\infty\equiv\frac{\partial_tA}{A}(r\gg r_{\rm v},t_0)\,,
\end{equation}
which is the ``global" Hubble constant. We define the following quantities normalized by $H_0^\infty$
\begin{align*}
    x&\equiv r\,H_0^\infty\,\\
    '&\equiv\partial_x\,\\
    t_H&\equiv t\,H_0^\infty\,\\
    \dot{~}&\equiv\partial_{t_H}
\end{align*}
Then, in the presence of a cosmological constant and ignoring radiation and neutrino components, the dynamics of the metric become,
\begin{equation}\label{eq:b-time-evol}
    \frac{\dot{b}(x,t_H)}{b(x,t_H)}=\sqrt{\frac{\tilde{\Omega}_{\rm m}(x)}{b^3}+\frac{\tilde{\Omega}_{\rm k}(x)}{b^2}+\tilde{\Omega}_{\Lambda}}\,.
\end{equation}
Note that our definitions of energy fraction parameters $\tilde{\Omega}$'s are different from those $\Omega$'s in \citet{Enqvist:2007vb}, and they are related by 
\begin{equation}\label{eq:Omegas-relation}
    \tilde{\Omega}_i=\left(\frac{H_0(x)}{H_0^\infty}\right)^2\Omega_i\,.
\end{equation}
$\tilde{\Omega}_{\rm m}(x)$ resembles the usual matter density parameter, but besides the $x$ dependence it now relates to the matter density via 
\begin{equation}\label{eq:matter-densisty}
    \rho_{\rm m}(x,t_H) = \frac{3(H_0^\infty)^2}{8\pi}\frac{\tilde{\Omega}_{\rm m}+x\,\tilde{\Omega}_{\rm m}'/3}{b^2(b+xb')}\,.
\end{equation}
Thus, the above relation only reduces to the FLRW case when both $\tilde{\Omega}_{\rm m}$ and $b$ are $x$ independent. Note that the positiveness of $\rho_{\rm m}$ poses a condition on the LTB model specification. The ``spatial curvature'' term in \eqref{eq:b-time-evol} is defined as 
\begin{equation}\label{eq:curvature}
    \tilde{\Omega}_{\rm k}(x)\equiv -k(x)/x^2\,.
\end{equation}
The constant $\tilde{\Omega}_{\Lambda}$ is associated with the cosmological constant. For our definition of $\tilde{\Omega}$'s, generally, the sum of all ``energy fractions'' does not equal to $1$ for a finite $x$, i.e., $\sum\tilde{\Omega}_i\neq1$. Instead, we have
\begin{equation}\label{eq:Omega_normalization}
    \tilde{\Omega}_{\rm m}(x)+\tilde{\Omega}_{\rm k}(x)+\tilde{\Omega}_{\Lambda} = \left(\frac{H_0(x)}{H_0^\infty}\right)^2\,.
\end{equation}
evaluating the above equation at $x\gg x_{\rm v}\equiv r_{\rm v}H_0^\infty$, 
we have $\tilde{\Omega}_{\Lambda}=1-\Omega_{\rm {m}}^\infty-\Omega_{\rm k}^\infty$. We assume $\Omega_{\rm k}^\infty=0$ for an asymptotically flat universe.

There are two independent functions to be specified to determine the physical content of the LTB metric, which can be chosen to be $\tilde{\Omega}_{\rm m}(x)$ and $\tilde{\Omega}_{\rm k}(x)$. A commonly adopted way is to specify the form of $\tilde{\Omega}_{\rm m}(x)$ and use a ``constant big bang time'' condition to specify $\tilde{\Omega}_{\rm k}(x)$, e.g., for a local void/overdense region,
\begin{align}
    \tilde{\Omega}_{\rm m}(x)&=\Omega_{\rm {m}}^\infty\left(1+\delta_{\rm v}\frac{1+\exp(-x_{\rm v}/w_{\rm v})}{1+\exp\big[(x-x_{\rm v})/w_{\rm v}\big]}\right) \label{eq:Omx_spec}\,,\\
    t_H^0-t_H^B&\equiv\int_0^1\frac{{\rm d}b}{b\sqrt{\frac{\tilde{\Omega}_{\rm m}(x)}{b^3}+\frac{\tilde{\Omega}_{\rm k}(x)}{b^2}+\tilde{\Omega}_{\Lambda}}}={\rm const.}\,,\label{eq:constant-BBT}
\end{align}
where $(\delta_{\rm v}, x_{\rm v}, w_{\rm v})$ specify the amplitude, characteristic radius, and transition width of the void/overdense region. 
Then, we can solve for the LTB metric using Eq.~\eqref{eq:b-time-evol}.

The LTB metric is spherical symmetric, thus light traveling toward us follows a radial trajectory. There is then only one parameter along such a geodesic, which can be chosen to be the redshift $z$
(but $z$ is not an affine parameter here), and $(x,\,t_H)$ are functions of $z$. To obtain the differential equations for $x$ and $t_H$, it is convenient to use a wavevector and we have the following:
\begin{enumerate}
    \item The wavevector $(k^\mu)\equiv\frac{{\rm d}x^\mu}{{\rm d} \lambda}$ follows $k^\mu k_\mu=0$, where $\lambda$ is an affine parameter. In particular, $k^{t_H}=\frac{{\rm d}t_H}{{\rm d}\lambda}$ and $k^x=\frac{{\rm d}x}{{\rm d}\lambda}$;
    \item For the metric given in Eq.~\eqref{eq:LTBmetric}, $k^{t_H}\propto(1+z)$ so that ${\rm d}k^{t_H}={\rm d}z$;
    \item The equation of motion of $k^{t_H}$ is
    \begin{equation}
    \begin{split}
        \frac{{\rm d}k^{t_H}}{{\rm d}\lambda}&=-\frac{(b+xb')(\dot{b}+x\dot{b}')}{1-k(x)}(k^r)^2\\
        &=-\frac{\dot{b}+x\dot{b}'}{b+xb'}(k^{t_H})^2\,.
    \end{split}
    \end{equation}
\end{enumerate}
With the above and eliminating $\lambda$, we have
\begin{align}
    \frac{{\rm d}x}{{\rm d}z}&=\frac{1}{1+z}\frac{\sqrt{1-k(x)}}{\dot{b}+x\dot{b}'} \label{eq:dx_dz}\\
    \frac{{\rm d}t_H}{{\rm d}z}&=-\frac{1}{1+z}\frac{b+xb'}{\dot{b}+x\dot{b}'}\label{eq:dt_dz}
\end{align}
The angular diameter distance and luminosity distance relation are given by (their ``duality'' relation does not change)
\begin{align}
    H_0^{\infty}d_{\rm A}(z)&=b\big(x(z),t_H(z)\big)\, x(z) \label{d_a-z}\,,\\
    d_{\rm L}(z)&=(1+z)^2d_{\rm A}(z) \label{d_L-z}\,.
\end{align}
Then, the angular size $\theta_{\rm d}$ reads
\begin{equation}\label{eq:theta_d-LTB}
    \theta_{\rm d}=\frac{b(z)r_{\rm d}}{d_{\rm A}}=\frac{b(z)r_{\rm d} H_0^\infty}{d_{\rm A}H_0^\infty}=\frac{r_{\rm d}H_0^\infty}{x(z)}\,.
\end{equation}
Setting $\Delta x=r_{\rm d}H_0^\infty$ in Eq.~\eqref{eq:dx_dz}, we obtain the span of the sound horizon in logarithmic redshift as
\begin{equation}\label{eq:Deltaz_z-LTB}
    \frac{\Delta z}{z}=r_{\rm d}H_0^\infty\,\frac{1+z}{z}\frac{\dot{b}+x\dot{b}'}{\sqrt{1-k(x)}}\,.
\end{equation}
Thus, Eqs.~\eqref{eq:theta_d-LTB} and \eqref{eq:Deltaz_z-LTB} separate the global Hubble constant normalized comoving sound horizon ($r_{\rm d}H_0^\infty$) from the model parameters that describe the local void. Comparing Eqs.~\eqref{eq:theta_d-LTB} and \eqref{eq:Deltaz_z-LTB} to Eqs.~\eqref{eq:BAO-theta} and \eqref{eq:BAO-Deltazoz}, we can identify $f_{\rm M}(z)=x(z)$ and $\frac{1}{E(z)}=\frac{{\rm d}f_{\rm M}}{dz}$ as in the flat FLRW universe.

\section{Adopted Model Parameters}\label{sec:adopted-parameters}
Table \ref{tab:parameters} shows the parameters for the nonstandard models considered in Figure~\ref{fig:nonstandards}. The parameters are taken from best-fit results constrained by uncalibrated standard rulers (including the CMB measurement of $\theta_*$ and late-time BAO from DESI), or are chosen based on independent cosmological motivations.

\begin{table}[tbp]
    \centering
    \begin{tabular}{lll}
    \hline
    \hline
        Model & Parameters & Motivations \\
    \hline

    \parbox[t]{0.25\linewidth}{CPL DE} &
    \parbox[t]{0.25\linewidth}{
        $\Omega_{\rm m}=0.3418$\\
        $r_{\rm d}H_0=0.03165$\\
        $w_0=-0.5296$\\
        $w_a=-1.3764$
    } &
    \parbox[t]{0.4\linewidth}{
        Best-fit result constrained by uncalibrated standard rulers
        \citep{Wang:2025mqz} with the updated DESI BAO set.
    } \\
    \hline

    \parbox[t]{0.25\linewidth}{$w$CDM} &
    \parbox[t]{0.25\linewidth}{
        $\Omega_{\rm m}=0.282$ (fixed)\\
        $r_{\rm d}H_0=0.03091$\\
        $w=-0.892$ (fixed)
    } &
    \parbox[t]{0.4\linewidth}{
        Parameters $\Omega_{\rm m}$ and $w$ reported in
        \citet{Dong:2023jtk}.
    } \\
    \hline

    \parbox[t]{0.25\linewidth}{Quintessence axion} &
    \parbox[t]{0.25\linewidth}{
        $\Omega_{\rm m}=0.3728$\\
        $r_{\rm d}H_0=0.03098$\\
        $\log_{10}(m_A/H_0)=1.22$\\
        $\epsilon=9.94$
    } &
    \parbox[t]{0.4\linewidth}{
        Best-fit result constrained by uncalibrated standard rulers.
        The model parameters are the quintessence axion mass $m_A$
        and initial field value parameterized by $\epsilon$;
        see details in \citep{Lin:2025gne}.
    } \\
    \hline

    \parbox[t]{0.25\linewidth}{LTB local void} &
    \parbox[t]{0.25\linewidth}{
        $\Omega_{\rm m}=0.3075$\\
        $r_{\rm d}H_0^\infty=0.03353$\\
        $\delta_{\rm v}=-0.1$ (fixed)\\
        $x_{\rm v}=0.4$ (fixed)\\
        $w_{\rm v}=0.05$ (fixed)
    } &
    \parbox[t]{0.4\linewidth}{
        A Gpc-scale local void proposed in \citep{Ding:2019mmw}
        to resolve the Hubble tension.
        Setting $x_{\rm v}=0.4$ corresponds to a void
        with a scale of $\sim1.7\,\mathrm{Gpc}$.
    } \\
    \hline

    \parbox[t]{0.25\linewidth}{Curved $\Lambda$CDM} &
    \parbox[t]{0.25\linewidth}{
        $\Omega_{\rm m}=0.3418$\\
        $r_{\rm d}H_0=0.03165$\\
        $\Omega_{\rm K}=-0.03$ (fixed)
    } &
    \parbox[t]{0.4\linewidth}{
        A mild indication of a closed universe from CMB
        anisotropies discussed in \citep{DiValentino:2019qzk}.
    } \\
    \hline
    \hline
    \end{tabular}

    \caption{Parameters of the nonstandard models shown in
    Figure \ref{fig:nonstandards}. All models are incorporated
    with uncalibrated $\theta_*$.}
    \label{tab:parameters}
\end{table}

\section{Asymptotic behaviors in the BAO phase diagram}\label{sec:asymptotic-behaviors}
For the high-redshift regime (corresponding to small $\theta_{\rm d}$), the $\Lambda$CDM trajectory follows an approximate relation that can be derived as follows:
\begin{align*}
    \theta_{\rm d}(z)=&\frac{r_{\rm d}H_0}{\int_0^z\frac{d z'}{E(z')}}\\
    \simeq&\frac{r_{\rm d}H_0}{f_{\rm M}(z_*)-\frac{1}{\sqrt{\Omega_{\rm m}}}\int_z^{z_*}\frac{d z'}{(1+z')^{3/2}}}\\
    \simeq& \frac{r_{\rm d}H_0/f_{\rm M}(z_*)}{1+\frac{2r_{\rm d}H_0}{f_{\rm M}(z_*)}\frac{1+z}{r_{\rm d}H_0\sqrt{\Omega_{\rm m}(1+z)^3}}}\\
    \simeq &\frac{\theta_{\rm d}^{\rm rec}}{1+\frac{2\theta_{\rm d}^{\rm rec}}{\Delta z/z}}\,.
\end{align*}
We have assumed that $z$ is sufficiently large such that $1+z$ can be approximately replaced by $z$ in the last step, yet still much smaller than $z_*$ so that the $z_*$ contribution in the above integral can be neglected in the third step. This approximation is valid, for example, in the range $15 \lesssim z \lesssim 30$, corresponding to the epoch of reionization. It then gives Eq.~\eqref{eq:LCDM-curve-EOR}. This regime is ideal to test models such as decaying dark matter \citep{Vattis:2019efj}. 

For the low-redshift regime (corresponding to large $\theta_{\rm d}$), we can expand $f_{\rm M}$ in terms of the deceleration parameter $q_0$, which, following \citet{Visser-Matt-2004}, reads
\begin{equation}\label{eq:fz-q0-j0}
    f_{\rm{M}}(z)=z-\frac{1}{2}(1+q_0)z^2+\mathcal{O}(z^3)\,.
\end{equation}
This gives
\begin{equation}\label{eq:Ez-q0-j0}
    E(z)=\frac{1}{{\rm d}f_{\rm M}/{\rm d}z}=1+(1+q_0)z+\mathcal{O}(z^2)\,.
\end{equation}
By combining Eqs.~\eqref{eq:BAO-theta},\eqref{eq:BAO-Deltazoz}, \eqref{eq:fz-q0-j0} and \eqref{eq:Ez-q0-j0} and eliminating $z$, we obtain
\begin{equation}\label{eq:PhaseCurve-q0-j0}
    \frac{\Delta z}{z}\simeq \theta_{\rm d}+\frac{1}{2}(1+q_0)r_{\rm d}H_0\,.
\end{equation}
To understand why the $\Lambda$CDM trajectory also exhibits only a small variation in the low-redshift regime, we note that $q_0=-1+\frac{3}{2}\Omega_{\rm m}$. Then,
\begin{equation}\label{eq:LCDMcurve-lowz}
\frac{\Delta z}{z}\simeq\theta_{\rm d}+\frac{3}{4}\Omega_{\rm m}r_{\rm d}H_0\,.
\end{equation}
When incorporated with uncalibrated $\theta_*$, the quantity $\frac{3}{4}\Omega_{\rm m}r_{\rm d}H_0$ does not vary substantially due to the anti-correlation between $\Omega_{\rm m}$ and $r_{\rm d}H_0$. For example, varying $\Omega_{\rm m}$ within the conservative range $[0.25,\,0.35]$ changes $\frac{3}{4}\Omega_{\rm m}r_{\rm d}H_0$ only from $0.0068$ to $0.0083$, which is also reflected by the light horizontal band in Figure~\ref{fig:nonstandards}. 

The lowest-order relation between $\theta_{\rm d}$ and $\Delta z/z$ at low redshift is $\frac{\Delta z}{z}=\theta_{\rm d}$, which follows from the Hubble–Lemaître law and is valid for all cosmological models; also see the $z=0$ limit in the Alcock-Paczyński test \citep{AP-test:1979Natur}. In practice, BAO measurements are made at finite redshifts, where model-dependent deviations from $\frac{\Delta z}{z}=\theta_{\rm d}$ become visible. Nonstandard models can exhibit larger variations in the offset $\frac{1}{2}(1+q_0)r_{\rm d}H_0$ appearing in Eq.~\eqref{eq:PhaseCurve-q0-j0}. If a model shares a similar high-redshift behavior with $\Lambda$CDM, a larger offset at low redshift necessarily implies a different slope of the BAO phase curve at finite redshifts, as in the case of CPL DE.

The above discussion shows that the tight BAO phase-space relation in $\Lambda$CDM is primarily enabled by the strong CMB constraint on $\theta_*$ (even analyzed with uncalibrated sound horizon). It also shows that while the late-time intercept of the $\Lambda$CDM trajectory still has certain variation, its slope is always close to unity.

The low- to intermediate-redshift $\Lambda$CDM trajectory can be parameterized by Eq.\eqref{eq:LCDM-curve-approximation}. The best-fit coefficients for three representative cases are listed in Table \ref{tab:LCDM-trajectory-fit}. All coefficients are remarkably stable, particularly the slope parameter $c_1$, motivating our focus on its comparison with the current DESI BAO measurements. By contrast, the variation in $c_2$ accounts for most of the residual variation among the $\Lambda$CDM trajectories, consistent with the late-time asymptotic behavior discussed above.
\begin{table}[t]
\centering
\caption{Best-fit coefficients in Eq.~\eqref{eq:LCDM-curve-approximation} for the $\Lambda$CDM trajectory in three representative cases over the range $\theta_{\rm d}\in[0.025,\,0.1]$. The late-time slope coefficient $c_1$ is remarkably stable, whereas the variation in $c_2$ accounts for most of the late-time variation of the $\Lambda$CDM trajectory.}
\label{tab:LCDM-trajectory-fit}
\begin{tabular}{rcccc}
\hline
Case & $c_1$ & $c_2$ & $c_3$ & $c_4$ \\
\hline
Uncalibrated standard rulers best-fit, $\Omega_{\rm m}=0.2957$ & 0.9940 & 0.008839 & $1.907\times10^{-4}$ & $5.140\times10^{-6}$ \\
$\Omega_{\rm m}=0.25$ & 0.9944 & 0.008028 & $1.965\times10^{-4}$ & $5.180\times10^{-6}$ \\
$\Omega_{\rm m}=0.35$ & 0.9937 & 0.009717 & $1.823\times10^{-4}$ & $5.103\times10^{-6}$ \\
\hline
\end{tabular}
\end{table}

\bibliography{reference}
\bibliographystyle{aasjournalv7}

\end{document}